# Deposition-Based Three-Dimensional Polarity Control of Sputtered Aluminum Nitride

Giovanni Esteves,[1,]* Travis R. Young,[1] Xiaolei Tong,[3] Paul G. Kotula,[2] Pedram Yousefian,[3] Zichen Tang,[3] Andrew I. Young,[1] Erica C. Feehery,[3] and Roy H. Olsson III[3]

1. Microsystems Engineering, Science and Applications (MESA) Complex, Sandia National Laboratories, Albuquerque, NM
2. Materials Characterization and Performance, Sandia National Laboratories, Albuquerque, NM
3. Department of Electrical and Systems Engineering, University of Pennsylvania, PA

* *Corresponding author: gesteve@sandia.gov*

# I. Abstract

Spatial polarity control through sputter deposition is demonstrated in aluminum nitride (AlN). Small, controlled $O_2$ additions during reactive sputtering are shown to switch film polarity from nitrogen-polar to metal-polar, enabling polarity-inverted stacks in a single deposition run. Film bulk acoustic wave resonators identify the maximum $O_2$ addition by showing that an n=2 thickness-extensional response is observed up to 2% $O_2$ in the inverted layer. At $\geq$3% $O_2$, the metal-polar layer becomes effectively nonpiezoelectric, and the n=1 fundamental mode emerges. The use of a polarity nucleation layer (PNL), a thin oxygen-rich AlN film, enables polarity-inverted stacks with minimal $O_2$ content and shows that polarity inversion is initiated and self-propagated through the remainder of the film. The PNL, in conjunction with the polarity template, enables two-dimensional polarity control, confirmed by piezoresponse force microscopy and measured Lamb wave resonators with varied polarity-inverted pitches. This method provides a scalable route to three-dimensional spatial polarity engineering in AlN and related materials, enabling new architectures in piezoelectric and nonlinear optical technologies.

# II. Main

## i. Introduction

Aluminum nitride (AlN) films are a versatile material platform for piezoelectric microelectromechanical systems (piezoMEMS) and integrated photonics. In piezoelectric applications, AlN provides the electromechanical coupling central to radio-frequency (RF) filters, resonators, and MEMS-based sensors and actuators, while offering high thermal stability and compatibility with wafer-scale fabrication.[1-3] Beyond acoustics, its broad optical transparency from ultraviolet to infrared, low optical propagation loss, and wafer-scale fabrication are driving its use in integrated nonlinear and electro-acousto-optic photonic systems. Together, these strengths make AlN compelling for next-generation devices that integrate RF, acoustic, mechanical, and photonic functionality on a single chip.

Polarity-inverted devices incorporate regions of opposing crystallographic polarity and can outperform their unipolar counterparts through enhanced electromechanical coupling. Polarity can be reversed by changing crystal orientation or, in switchable ferroelectric films, by electric-field poling. AlN and related wurtzite nitride alloys (e.g., $Al_{1-x}Sc_xN$, $Al_{1-x}B_xN$) can exhibit ferroelectric switching under appropriate conditions. Their polarity is commonly described as metal-polar (M-polar, +P) or nitrogen-polar (N-polar, -P), corresponding to polarization up and down, respectively. Both lateral and through-thickness periodic poling have been demonstrated in overtone resonators.[4-6] However, lateral polarity engineering is less commonly reported and critical for next-generation nonlinear photonics, where confined optical modes typically propagate in the plane of the film.[7]

Growing interest in nonlinear frequency conversion is extending domain engineering from periodically poled lithium niobate to wurtzite nitride thin films and related ferroelectrics. Patterned polarization domains allow quasi-phase-matched $\chi(2)$ processes in confined waveguides, enabling compact optical amplifiers and nonclassical light sources. Realizing scalable devices requires reliable polarization inversion and uniform sub-micron domains whose geometry aligns with nanophotonic waveguides. In thin-film lithium niobate, established electric-field poling methods must be adapted to processed films while maintaining precise domain width across the wafer, and co-integration with other materials adds the complexity of heterogeneous integration. Electrically poled wurtzite nitride films face similar domain-control challenges, compounded by high switching fields (>3 MV/cm) that can broaden domains and make their width sensitive to electrode geometry and poling voltage.[7] The deposition and removal of poling electrodes further complicate processing.

Deposition-based polarity control greatly simplifies polarity-inverted device fabrication by eliminating electrical poling. Through-thickness polarity control in AlN/AlScN has been demonstrated using oxygen,[8-10] oxygen and post annealing on sapphire substrates,[11, 12] RF sputter deposition and combining multiple deposition methods,[13, 14] alloying,[15-18] electrical poling, [5, 19] and film transfer.[20] Lateral polarity control is less common, with demonstrations typically relying on electrical poling. Previously reported deposition-based approaches use metal-organic chemical vapor deposition (MOCVD) on prepatterned AlN layers grown by low-temperature MOCVD, [21-24] or disrupting M-polar growth on MOCVD grown AlN using patterned $SiO_2$ layers.[25] However, the additional processing steps, residual stress, thermal requirements, and substrate constraints associated with the MOCVD approach limit its compatibility with established device manufacturing processes.

This study demonstrates wafer-scale lateral (two-dimensional) and thickness (one-dimensional) polarity control of sputtered-only AlN films, enabling deposition-based polarity engineering for polarity-inverted devices. Polarity engineering refers to the intentional arrangement of crystallographic polarity, whereas polarity-inverted describes structures incorporating regions of opposing polarity. Introducing small amounts of $O_2$ during deposition drives the transition from N-polar to M-polar growth for thickness polarity control. Lateral polarity control uses polarity templates, surface preparation, and a polarity nucleation layer to initiate self-propagating polarity at the polarity template. This wafer-scale approach offers an efficient route to three-dimensional polarity-engineered wurtzite nitrides for emerging piezoelectric, nonlinear optics, and quantum photonic technologies.

## ii. Impact of $O_2$ Incorporation

Oxygen incorporation can drive polarity-inversion in as-deposited AlN films while altering its structural and optical properties, including reductions in deposition rate, crystalline quality, and refractive index. As the $O_2$ percentage increased from 0.5% to 4%, the deposition rate (9.83 Å/s at 0%) decreased by approximately 2.4 Å/s, indicating that $O_2$ incorporation strongly alters the reactive sputtering process. Ellipsometry, shown in Figure 1 (a), reveals a reduction in refractive index with increasing $O_2$ addition, with nominally pure AlN exhibiting a refractive index of 2.07 at 633 nm wavelength. The refractive index decreases linearly up to 2% $O_2$, plateaus through ~3% $O_2$, and then decreases to 1.90 when depositing up to 5% $O_2$. This reduction below the expected value for near-stoichiometric AlN suggests the onset of $Al_xO_yN$ formation, particularly for $O_2$ additions above 2%.[26, 27] Rocking curve measurements of the AlN 002 reflection are used to characterize crystallographic texture, where a narrower full width at half-maximum (FWHM) indicates stronger *c*-axis crystallographic alignment. From Figure 1 (b), the AlN 002 FWHM increased with increasing $O_2$, indicating loss of *c*-axis texture. A substantial increase in FWHM was observed between 2% and 3% $O_2$, while additions beyond 3% produced diffraction patterns resembling non-crystalline films, indicating insufficient long-range crystalline order, consistent with AlN films RF-sputtered with $O_2$.[8]

Significant changes in film stress with $O_2$ incorporation are evident from radius-of-curvature measurements acquired before and after deposition, together with X-ray diffraction (XRD) of both N-polar and M-polar films. For 500-nm-thick films deposited on Si with constant substrate bias, the residual stress evolves from approximately -130 MPa at 0% $O_2$ to 320 MPa at 1% $O_2$ and 160 MPa at 2% $O_2$, before becoming strongly compressive at higher $O_2$ concentrations, reaching -540 MPa at 3% $O_2$ and -1.86 GPa at 4% $O_2$ (Figure 1 (c)). Thus, the addition of 1% $O_2$ increases the tensile stress by approximately 450 MPa relative to the 0% $O_2$ N-polar film, whereas further $O_2$ incorporation drives the films toward increasingly compressive stress. Consistent with this behavior, the AlN 002 reflection shifts to higher $2\theta$ for films deposited with 1% $O_2$ on both Si and sapphire, indicating a contraction of the out-of-plane lattice parameter. For films deposited on sapphire, the AlN 102 and 002 reflections were measured to determine the in-plane lattice parameter ($a$), see Figure S1 in the supplementary information. The 500-nm-thick N-polar and M-polar films exhibit lattice parameters of 3.1154/3.1224 Å for $a$ and 4.9772/4.9648 Å for $c$, respectively. The larger $a$ and smaller $c$ lattice parameters of the M-polar film are consistent with the increased tensile stress measured by radius-of-curvature in the 1% $O_2$ M-polar film.

To determine polarity of as-deposited films, films were exposed to potassium hydroxide (KOH) followed by microstructural observation. Nitrogen-polar films etch readily in KOH and produce large mound-like structures in polycrystalline films, Figure 1 (e), consistent with exposed {10-11} facets. Metal-polar films sputtered with $O_2$, Figure 1 (f), are KOH resistant and show a smoother web-like microstructure after KOH exposure. Polycrystalline M-polar films, though resistant to the etchant, will eventually etch at a much slower rate due to the presence of grain boundaries and potential singular polarity-inverted grains. Figure 1 (d-f) shows SEM images of as-deposited AlN and films that are N-polar and M-polar ($O_2$ addition), identified by their resulting microstructure post wet etchant exposure. The resistance to KOH increases with higher $O_2$ addition.

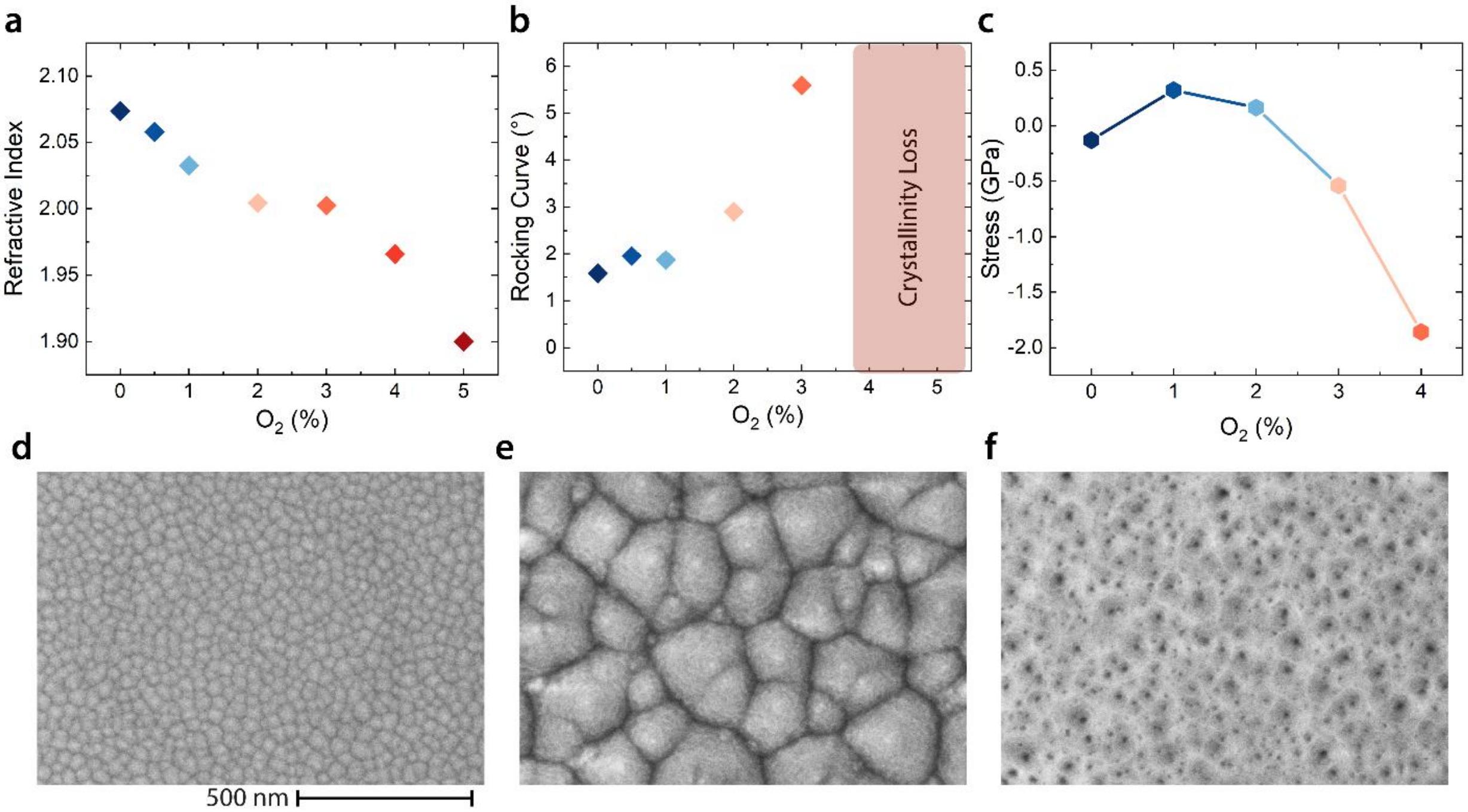

**Figure 1** Impact of $O_2$ addition on AlN films: (a) refractive index of approximately 500 nm-thick films, (b) AlN 002 rocking curve values, and (c) film stress. SEM images show a 1-μm-thick AlN film (d) before and (e, f) after exposure to 6 M KOH at room temperature. The distinct etched microstructures of N-polar and M-polar films aid in identifying film polarity where (e) is N-polar and (f) is M-polar.

### iii. Thickness Polarity Control

Polarity-inverted stacks are deposited by introducing $O_2$ to transition from N-polar to M-polar growth. Targeting two polarity-inverted films, the first layer starts with N-polar conditions, then $O_2$ is added to switch polarity to M-polar. The $O_2$ amount can be percent fractions (0.5-2%) and should remain low to invert the polarity and avoid reduced crystallinity. Atomic-resolution cross-sectional imaging, using scanning transmission electron microscopy (STEM), determines film polarity by directly evaluating the relative positions of Al and N atoms. In this approach, the Al–N dumbbell orientation provides a direct indicator of polarity. Figure 2 (a) shows that $O_2$ addition produces an abrupt interface, which may be highly defective, and is identified as polarity inversion onset. Atomic-resolution images from the top-half of the stack, where M-polar AlN is expected, show Al atoms displaced upward and laterally relative to the corresponding N atoms. In contrast, images from the bottom half of the stack, where N-polar AlN is expected, show Al atoms displaced downward and laterally relative to N atoms.

Time-of-flight secondary ion mass spectrometry (ToF-SIMS) depth profiling of a polarity-inverted AlN stack reveals oxygen at the polarity inversion interface, providing direct chemical evidence for the role of oxygen in polarity inversion. Figure 2 (b) shows the depth profile, where the sputter process begins at the film surface, M-polar layer, and proceeds toward the bottom N-polar layer. At a depth of ~500 nm, corresponding to the transition between the top and bottom halves of the film, the $^{18}O$ signal decreases sharply as the process transitions to the underlying N-polar layer. Near the polarity inversion, oxygen uptake occurs for ~50 nm before reaching a saturated level within the M-polar layer. The N-polar and M-polar layers can be identified by their relative oxygen content, which correlates with STEM measurements in Figure 2 (a), and suggests that $O_2$ triggers the polarity inversion before saturation.

To show polarity-inversion occurs at the onset of $O_2$, a polarity-inverted stack was deposited that uses a polarity nucleation layer (PNL). The PNL is an oxygen-rich AlN layer deposited with 3-4% $O_2$ at a thickness of ~3 nm, based on a timed deposition, that is used to create localized polarity-inversion. The first layer is deposited with 0% $O_2$ for N-polar growth, followed by the PNL, then the M-polar layer deposited with 0% $O_2$. The ToF-SIMS profile for this film stack, Figure 2 (b), shows one region of the film where the $^{18}O$ signal is high, which corresponds to the center of the film stack where the PNL layer is located. The resulting polarity-inverted AlN stack, verified through KOH exposure, is therefore low in $O_2$ content and exhibits a FWHM for its AlN 002 of 1.37° and a refractive index of 2.0794, which are consistent with an N-polar 1 μm AlN film. Thus, polarity inversion can be initiated by $O_2$ in a PNL and maintained without using $O_2$ during the remainder of the deposition.

Sputtered polarity control in AlN is a growth-front process, since AlN is not ferroelectrically switched after deposition and reversal of its polar axis requires an inversion domain boundary (IDB). The results presented suggest that controlled oxygen incorporation enables this boundary by driving local Al-O bonding, defect formation, and lattice distortion at the N-polar growth surface.[28] The strong thermodynamic preference for Al-O bonding promotes formation of a localized Al-O-N environment. This is consistent with prior STEM and electron energy loss spectroscopy (EELS) studies showing that oxygen can form a thin $Al_xO_yN_z$ layer that mediates conversion of N-polar AlN domains to M-polar.[29] This oxygen-influenced region is proposed to act as a polarity inversion or PNL, where local defect chemistry and strain relaxation provide a template that stabilizes subsequent M-polar AlN growth. As shown above, small oxygen additions during deposition can strongly alter the stress state of AlN relative to oxygen-free growth. The expanded in-plane lattice spacing observed in Figure S1 is consistent with an oxygen-influenced, locally strained nucleation region. Under continuous 1% $O_2$ incorporation, this coupled chemical and strain perturbation is proposed to promote IDB formation and stabilize the transition from N-polar to M-polar AlN growth over a certain thickness.

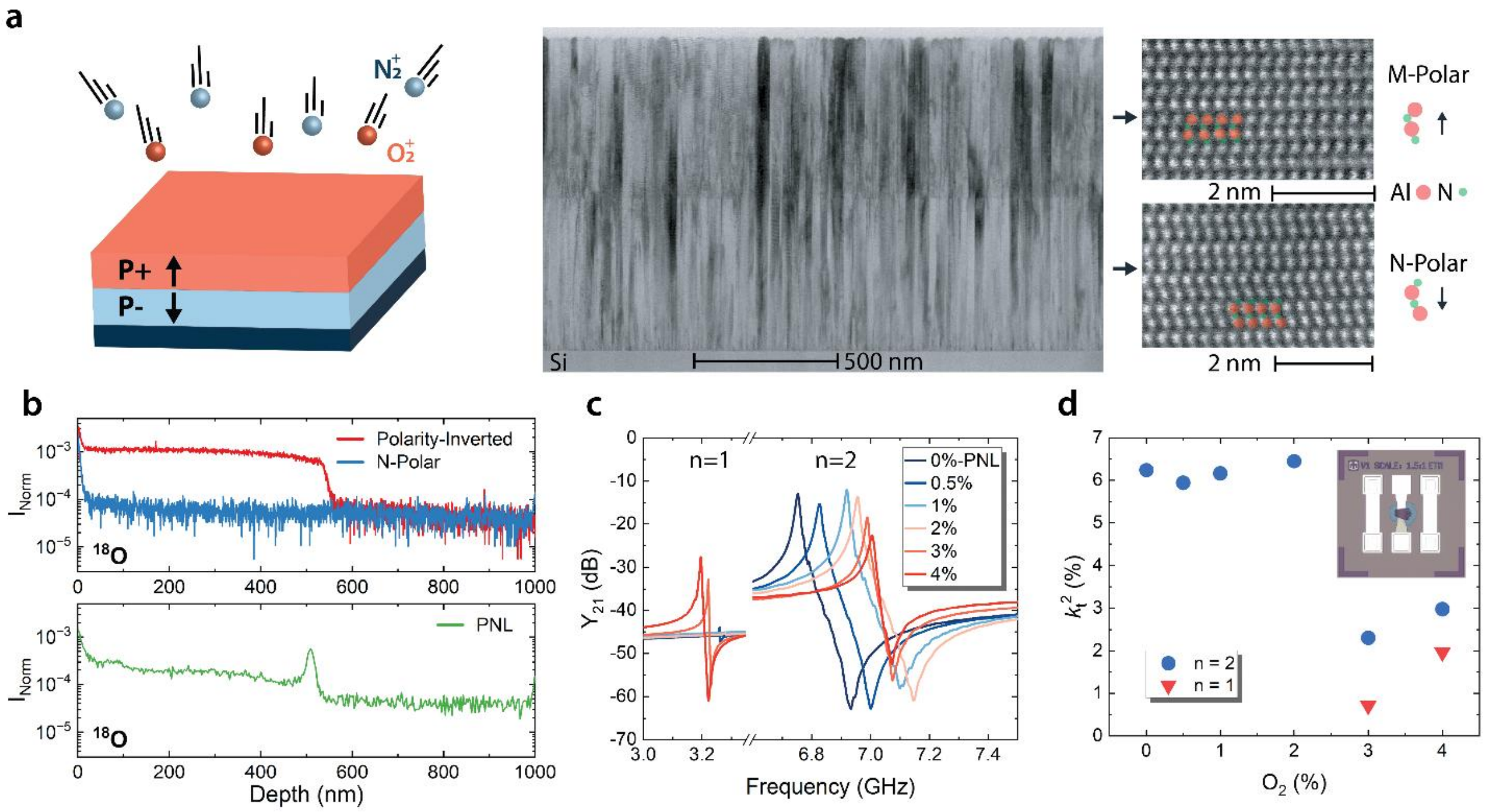

**Figure 2** (a) STEM cross-section of 1 μm-thick polarity-inverted AlN film stack deposited with 1% $O_2$ in the top layer. The top layer is M-polar and the bottom is N-polar. (b) ToF-SIMS profile of a polarity-inverted film stack with 1% $O_2$ added continuously throughout the deposition for the top M-polar layer, and a polarity-inverted stack with a polarity nucleation layer (PNL) in the center. A sole N-polar layer is plotted to highlight the relative oxygen uptake. (c) Measured admittance ($Y_{21}$), and (d) frequency-extracted thickness-extensional coupling ($k_t^2$) along with a fabricated polarity-inverted FBAR. The resonance near 7 GHz corresponds to the second-order (n=2) mode, whereas the resonance near 3.2 GHz represents the fundamental (n=1) mode.

## **a.** Polarity-Inverted Film Bulk Acoustic Wave Resonator

Through-thickness polarity control is used to fabricate film bulk acoustic wave resonators (FBARs), shown in Figure 2, that operate in the second-order thickness-extensional mode (n = 2), which is suppressed in unipolar FBARs due to strong charge cancellation. Admittance measurements ($Y_{21}$) in Figure 2 (c) were performed across wafers with varying $O_2$ in the M-polar layer. For $O_2$ additions ≤2%, the n=2 response is observed, confirming intended operation. However, for additions >2%, the fundamental mode (n=1) appears near 3.2 GHz. This behavior is consistent with degraded crystallinity in the M-polar layer above 2% $O_2$ addition. As the crystallinity of the M-polar layer deteriorates, its piezoelectric response decreases, causing it to behave like a non-piezoelectric layer. The extracted thickness-extensional electromechanical coupling coefficient ($k_t^2$), from Eq. 1, supports this interpretation in Figure 2 (d). Devices fabricated with ≤2% $O_2$ addition exhibited a $k_t^2$ near 6.5%, which is the expected coupling for AlN. Above 2% $O_2$, the $k_t^2$ decreased by more than 50%, while the fundamental mode emerged with a $k_t^2$ ~1%. At 4% $O_2$, a stronger fundamental response indicated a shift away from the intended n=2 operation and toward behavior dominated by the remaining N-polar piezoelectric layer.

The PNL FBAR in Figure 2 (d) reaches a $k_t^2$ of 6.2% and reaffirms that $O_2$ initiates polarity inversion and is not needed to maintain the inverted polarity. This FBAR has minimal $O_2$ content since the PNL was used instead of continuous oxygen introduction, mimicking the stack of the ToF-SIMS profile in Figure 2 (b). The FBAR stack starts with N-polar film (100% $N_2$), then the PNL is deposited using 3% $O_2$ at ~5 nm to initiate polarity inversion, followed by the remaining film at 100% $N_2$ that results in M-polar growth. Thus, the PNL initiates polarity inversion and enables self-propagating polarity when the deposition continues with 100% $N_2$. However, depositions where a proper inversion layer is not formed, or if an insufficient oxidation step is used, can result in the polarity reverting to N-polar through its thickness as the lattice relaxes. Thus, continuous use of $O_2$ through the deposition of the M-polar film does serve as a ‘force’ to continue M-polar favorable conditions that can be widely applied to various surfaces such as Al, Mo, Pt, SiN, and N-polar AlN.

### iv. Lateral Polarity Control

Lateral polarity growth is achieved by using the self-propagating polarity observed when using a PNL to achieve through-thickness polarity control and combining it with a patterned polarity template layer. A 50 nm-thick M-polar AlN layer is deposited onto Mo or Si, then patterned. The patterned M-polar layer acts as a polarity template for the targeted polarity inversion. The PNL is then deposited containing 3% $O_2$ followed directly by the main piezoelectric AlN film growth, as depicted in Figure 3 (a), where the teal layer (not drawn to scale) represents the ~3 nm PNL. The main piezoelectric film is deposited under conditions favorable for N-polar AlN growth. The polarity template, PNL, and main piezoelectric layer above the regions with patterned M-polar template in Figure 3 (a) are all M-polar, while the adjacent regions without the patterned M-polar template remain N-polar despite the presence of the 3 nm-thick PNL. Figure 3 (b) is a STEM cross-section that shows the polarity template and the main piezoelectric film both on and off the polarity template and PNL. A similar abrupt interface from the thickness-polarity control, Figure 2 (a), is shown at the interface of the polarity template (~50 nm) and the main piezoelectric film. The PNL is difficult to spot given that it is only ~3 nm thick based on a timed sputter deposition.

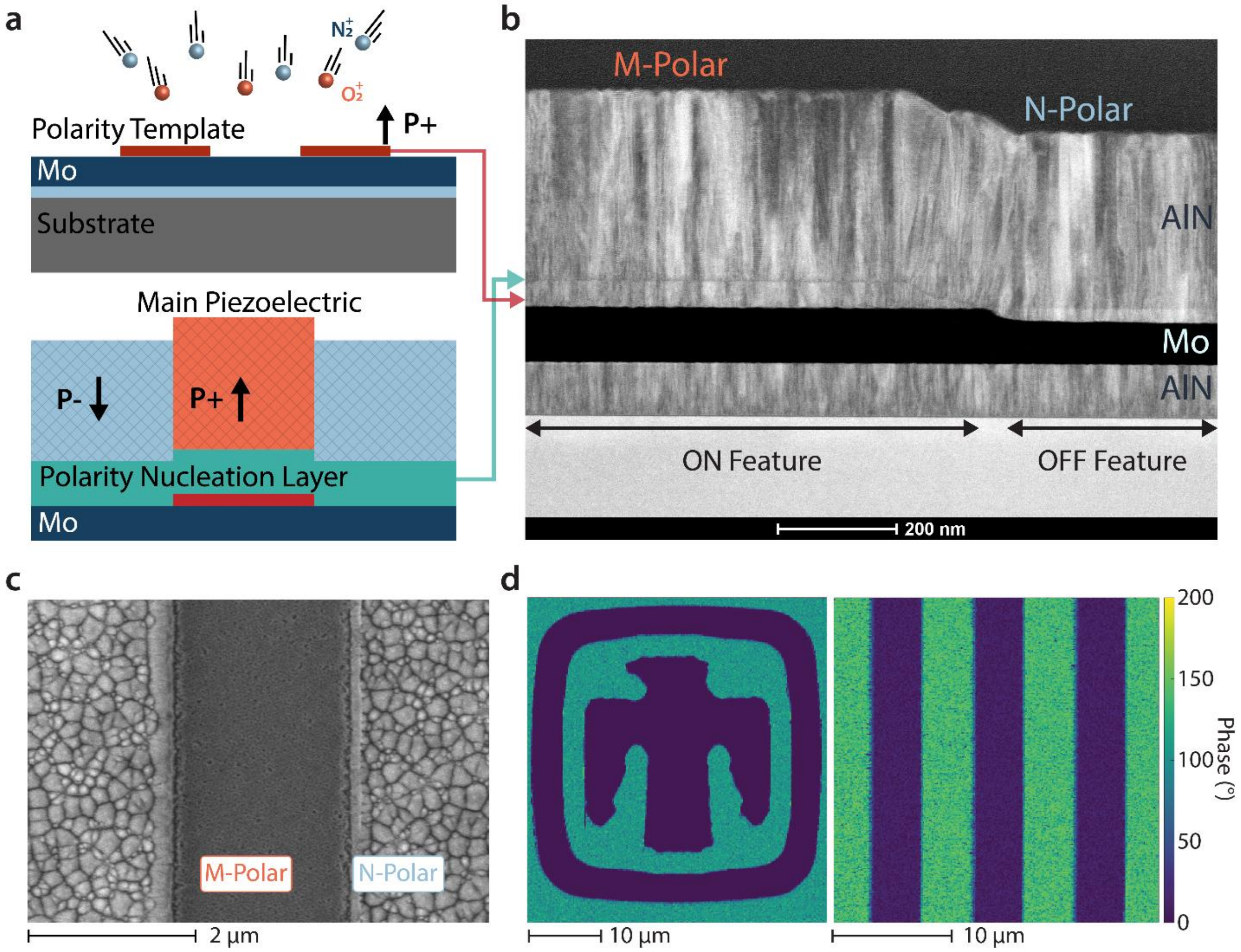

**Figure 3** (a) Illustration of an M-polar AlN patterned polarity template used to fabricate lateral polarity-inverted regions. (b) STEM cross-section of as-deposited lateral polarity-inverted AlN. The polarity template layer is shown at 50 nm, and regions of both M-polar and N-polar AlN are anticipated based on the polarity template location. (c) Lateral polarity-inverted regions shown by a partially etched AlN film displaying two distinct microstructures that identify the N-polar and M-polar regions, and (d) measured PFM phase response of the as-deposited AlN showing the Sandia Thunderbird logo and periodic polarity-inverted 4 µm linewidths.

To initially verify lateral polarity control, the sample is exposed to wet chemistry known for etching N-polar AlN relative to M-polar AlN. The as-deposited AlN film appears identical in both the N-polar and M-polar regions, with the M-polar region being slightly elevated due to the 50 nm template layer that was deposited and patterned. Figure 3 (c) demonstrates that immersing the sample in tetramethylammonium hydroxide (TMAH)-containing developer (AZ® 300 MIF) results in the etching of the N-polar region, while the M-polar region remains resistant to TMAH and exhibits a smoother surface, matching the microstructure of Figure 1 (f). Exposing another piece of the wafer to 6 M KOH for 2 minutes leaves only M-polar features, see Figure S2 in the supplementary information, with a step height of ~350 nm, which corresponds to 50 nm for the M-polar polarity template layer and 300 nm for the main piezoelectric film.

Piezoresponse force microscopy (PFM) was used to assess polarity inversion since the phase contrast is sensitive to out-of-plane polarization direction. Figure 3 (d) shows the measured phase response with PFM of lateral polarity-inverted AlN on top of Mo. The alternating phase regions correspond to different polarities where green regions are N-polar and dark regions are M-polar. Figure 3 (d) shows sharp phase contrast in periodic polarity-inverted 4 µm line widths and a Sandia Thunderbird from the same wafer as Figure 3 (c). Achieving lateral polarity control on Si wafers did require the use of higher temperature depositions since the crystallographic templating effect of Mo is superior to Si, see Supplementary Note | Lateral Polarity Control on Si and Figure S3. Ultimately, lateral polarity control is based on achieving self-propagating polarity at the polarity template while adjacent regions still support the growth of high-quality N-polar AlN.

Advancing lateral polarity control relies on scaling polarity template thickness and developing approaches that facilitate self-propagating polarity. The polarity template creates an undesirable step height and reduction below 5 nm can reduce defect density at each polarity-inverted boundary. In conjunction, AlN with sufficient crystal quality and polarity is desired, which is achieved by a lattice matched surface that is compatible with oxygen-mediated AlN growth. Using the PNL is a short and robust method to initiate self-propagating polarity but annealing in oxygen before deposition can be an alternative method. This approach requires conditions that allow a uniform IDB or self-propagating surface based on anneal time and $O_2$ exposure. The annealing approach was attempted for both thickness and lateral polarity control but led to mixed results. The PNL approach appears to instantaneously force M-polar growth rather than relying on diffusion through $O_2$ exposure since sputtering a new layer has its own adatom kinetics that can accelerate the process. In the adjacent regions, where N-polar growth occurs due to a lack of a M-polar polarity template, keeping the PNL thin $<3$ nm may be what allows for N-polar growth to be maintained since sputter deposited films usually have a high defect and small grain region within the first 10s of nm, allowing the N-polar deposition conditions to dominate the bulk of the growth.

### **a.** Polarity-Inverted Lamb Wave Resonator

Figure 4 (a) shows LWRs with varying AlN polarity-inverted regions. In Figure 4 (a) polarity-inverted regions for all devices were confirmed by PFM in Figure S4. In PI-LWRs, adjacent regions generate opposite-sign piezoelectric strain under the same applied field, creating the periodic excitation for laterally propagating symmetric Lamb waves. Conventional LWRs use interdigitated electrodes to set this periodicity, while PI-LWRs can use continuous electrodes, reducing series resistance at high frequencies. The polarity-inversion period sets the acoustic wavelength and, together with the mode-dependent phase velocity, determines the resonance frequency. Shorter periods yield higher frequencies, analogous to reducing electrode pitch in conventional LWRs. Changes in inversion period may also affect electromechanical coupling through the thickness-to-wavelength ratio and the interaction between the electric field and acoustic strain, as observed for changes in electrode pitch in conventional LWRs.[30] The pitch denotes the polarization-inversion period at 50% duty cycle.

The S-parameter response of PI-LWR provides evidence of successful lateral deposition-based polarity-inversion. Figure 4 (b) shows the $Y_{21}$ vs. frequency of a lateral unipolar device (red) and a 7.2 µm pitch PI-LWR that resonates near 1150 MHz. The unipolar device shows the fundamental resonance at 89 MHz, consistent with a half-wavelength resonator (width=50 µm). In PI-LWRs, no resonance is observed at 89 MHz despite having the same physical dimensions as the unipolar device. Subsequently, the unipolar devices do not resonate near 1150 MHz, due to the lack of polarity-inverted regions. Figure 4 (c) illustrates various resonances of PI-LWR with varying pitch of 14.4, 7.2, 3.6, and 1.8 µm. As the pitch decreases, the resonance frequency increases even with the resonators having the same physical dimensions. The size of each polarity-inverted region within a device follows half the pitch, so the devices with a pitch of 14.4 µm and 1.8 µm have polarity-inversion regions of 7.2 µm and 0.9 µm, respectively. Measurements are shown in Figure S9 and S10 in the supplementary information.

Summarizing performance of all tested devices, Figure 4 (d) shows the frequency-extracted LWR coupling ($k_l^2$), from Eq. 2, for both PI-LWR and unipolar devices. Devices maintain a $k_l^2$ of ~1% down to a 7.2 µm pitch, with coupling exceeding 2% for some of the 1.8 µm pitch devices. This trend is consistent with reports for LWRs with thickness-to-wavelength ratios >0.1 and periodically poled AlScN LWRs.[4, 30] Despite the thin 350 nm film, the unipolar LWR performs comparably to reported AlN LWRs. Improvements are possible through device design, electrode optimization, and polarity-inverted film growth. For example, devices on Pt bottom electrodes exhibited lower $k_l^2$ compared to Mo and had weak unipolar responses. See Figure S5 in the supplementary information. It is suspected that using $O_2$ for lateral polarity control requires some reactivity with the deposited surface or additional time to react, in which Pt has little reactivity to $O_2$ compared to Mo and Si. Additionally, though a 50% duty cycle was targeted for each PI-LWR, experimentally measured linewidths on devices at the wafer center and edge show deviations from nominal widths. Unipolar FBARs on the same wafer, Figure 4 (e), show strong fundamental thickness-extensional responses for a 350 nm AlN film sandwiched between an AlN/Mo (50/100 nm) bottom electrode and Ti/Al (10/100 nm) top electrode. These FBARs are M-polar, as confirmed through PFM shown in Figure S6 in the supplementary information.

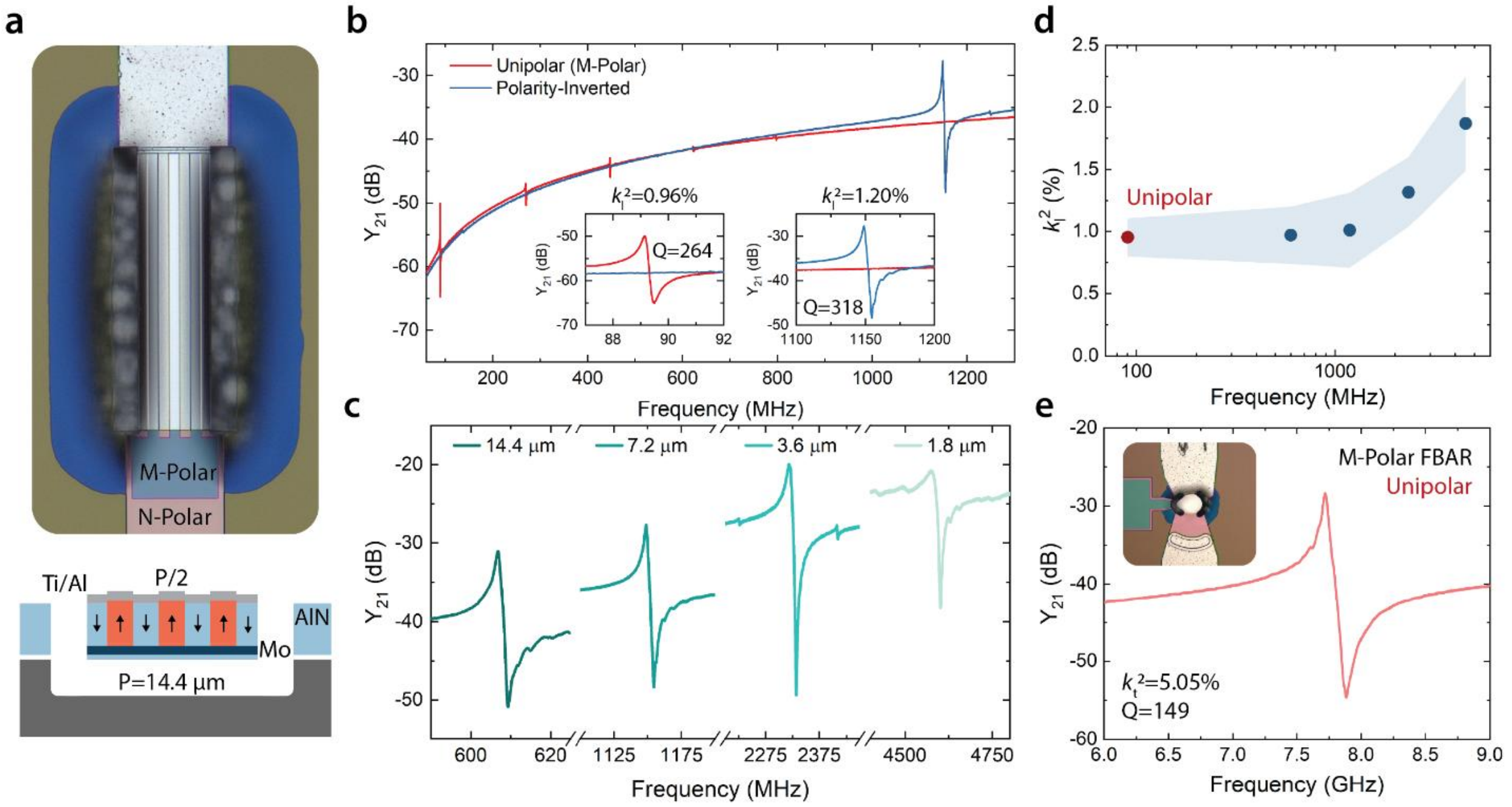

**Figure 4** (a) Fabricated PI-LWR and (b) measured admittance of PI- and unipolar LWR. (c) Varying the polarity-inverted region pitch (P) enables different resonance frequencies to be targeted. (d) Average $\boldsymbol{k_l^2}$ of unipolar and PI-LWR, with shaded regions representing the standard deviation. (e) Measured admittance of unipolar FBAR on the same wafer. All unipolar devices are M-polar.

Unipolar LWRs and FBARs were used to estimate the piezoelectric coefficients of M-polar regions that are achieved using the polarity template. The polarity template is patterned before the main piezoelectric film is deposited. In unipolar devices the polarity template remains continuous across the device, resulting in an M-polar unipolar resonator. Using AlN elastic constants from Ref. [31], piezoelectric coefficients ($e_{33}$, $d_{33}$, $e_{31}$, and $d_{31}$) of the M-polar region were estimated from the 350 nm unipolar FBAR and LWR measurements using Eq. 3-6. These equations relate the FBAR $k_t^2$ and LWR $k_l^2$ to the piezoelectric coefficients through elastic stiffness ($c_{ij}$) and compliance ($s_{ij}$). The estimated $e_{33}$ is 1.33 $C/m^2$, approximately 14% below epitaxial AlN, while $d_{31}$ is -1.72 pC/N, approximately 35% lower.[31] Compared to N-polar AlN sputtered films, $d_{33,f}$ calculated by dividing $e_{33}$ by $c_{33}$, is ~8% lower.[32] Although these estimates assume that the measured resonator coupling accurately reflects the intrinsic material properties, they indicate that the M-polar regions remain strongly piezoelectric and contribute to resonance in PI-LWR.

# III. Conclusion

Aluminum nitride film polarity can be switched from N-polar to M-polar within a single sputter deposition process, enabling deposition-based lateral and thickness polarity engineering at wafer scale. The optimal $O_2$ range to enable polarity-inversion is ~0.5–2%, balancing reliable polarity inversion with sufficient crystallinity and strong piezoelectric transduction. Polarity inversion occurs when $O_2$ is introduced into the deposition process and is used to create a thin polarity nucleation layer (PNL) enabling polarity-inverted AlN stacks with minimal $O_2$. For thickness polarity-inverted devices, the PNL serves to quickly create an inversion domain boundary, and for lateral polarity control, the PNL initiates self-propagating polarity at a polarity template while adjacent regions support the growth of N-polar AlN. Lateral polarity-inverted regions were confirmed through three methods: (1) observing the resulting microstructure post partial wet etching, (2) measuring strong phase contrast with piezoresponse force microscopy, and (3) testing of polarity-inverted Lamb wave resonators (PI-LWR) with continuous electrodes. Together, these results demonstrate a process-to-device framework for next-generation piezoelectric devices, nonlinear optical structures, and emerging quantum material platforms with spatial polarity control needs at thicknesses or features that are unfeasible to achieve by electrical poling.

# IV. Experimental

## i. Reactive Sputter Deposition

Aluminum nitride films were deposited at 150 or 200 mm wafer scale by reactive sputtering in a cluster tool using a 99.999% purity Al target. Films deposited on Mo were deposited at 350°C using $N_2$-based reactive sputtering, with $O_2$ added as needed for polarity-control. Meanwhile, for lateral polarity control on Si, depositions were at 450°C to increase the *c*-axis texture of the AlN. All depositions were performed using pulsed-DC excitation at 100 kHz, 3-4 mTorr pressure, and an applied substrate bias was used to systematically tailor the film stress during growth. The percentage of $O_2$ in the chamber is based on the gas flow rate where 1 sccm of $O_2$ and 99 sccm of $N_2$ represent 1% $O_2$ in the sputter process.

## ii. Film Characterization

Optical and structural characterization techniques were used to evaluate the thickness, refractive index, and crystallographic texture of the sputtered AlN films. Film thickness and refractive index were measured by spectroscopic ellipsometry using a J.A. Woollam system.

Structural characterization was conducted by X-ray diffraction (XRD) on a PANalytical X’Pert PRO MRD system to assess crystallographic orientation and out-of-plane texture. The rocking-curve FWHM of the AlN 002 reflection was used to evaluate *c*-axis texture quality, while the $\theta$–$2\theta$ AlN 002 peak position was used to assess lattice-spacing shifts related to strain, stress, and growth conditions.

Scanning transmission electron microscopy (STEM) was used to examine the cross-sectional microstructure and determine the polarity of various AlN films. Cross-sectional transmission electron microscopy specimens were prepared from the thin film samples using a Ga-source dual-beam focused ion beam system (FEI Helios G2). Ex situ lift-out was used to isolate electron-transparent lamellae for microstructural analysis. The prepared specimens were examined using an FEI Titan G2 80–200 scanning transmission electron microscope operated at 200 kV. The microscope was equipped with a probe-forming spherical aberration corrector and four silicon-drift energy-dispersive X-ray spectroscopy detectors.

Time-of-Flight Secondary Ion Mass Spectrometry (ToF-SIMS) depth profiling was performed on blanket films of AlN on Si to track the oxygen content in the film with depth. Conditions used were a 25 kV $Bi^{1+}$ primary ion beam operated in high-current bunched (HC-BUNCHED) mode. Negative secondary ions were collected from a $40 \times 40$ $\mu m^2$ analysis area. Material removal was performed using a 1 kV $Cs^+$ sputtering beam rastered over a $300 \times 300$ $\mu m^2$ area in non-interlaced mode.

Piezoresponse force microscopy (PFM) was performed using an Asylum Research MFP-3D atomic force microscope to characterize the lateral polarity-inverted regions of the as-deposited AlN films. Conductive Bruker FMV-Pt probes with a nominal resonance frequency of 75 kHz and spring constant of 2.8 N/m were used. Measurements were carried out in dual AC resonance tracking (DART) mode, in which two drive frequencies near the cantilever contact resonance are simultaneously applied to track resonance shifts during scanning, improving the stability and sensitivity of the PFM response. The drive frequency was around 325 kHz, with an applied AC drive voltage of 13–16 V. For analysis, the phase retrace 2 channel was used for cleaner contrast. A phase contrast of approximately 180° was observed, confirming the presence of lateral polarity-inverted domains in the as-deposited AlN films.

### iii. Wet Etch Polarity Determination

Wet etching was used to determine the polarity of as-deposited films given that N-polar films are susceptible to both Tetramethylammonium hydroxide (TMAH) and potassium hydroxide (KOH) and etch much faster than M-polar films. In separate instances, developer such as AZ® 300 MIF was used and 6 M KOH for a more aggressive approach. When AlN is exposed to either etchant, polarity determination can be made by its resulting microstructure that was imaged using scanning electron microscopy. The M-polar films exhibit a smoother structure that is web-like compared to the N-polar films that tend to form hillocks and expose the {10-11} planes that are commonly reported in various KOH wet etch studies of N-polar AlN.[33, 34]

## iv. Fabrication and Testing of Polarity-Inverted Devices

### a. Film Bulk Acoustic Wave Resonator

A simplified process flow can be found in Figure S7. The key distinction from many other piezoelectric MEMS process flows is that at the point of AlN deposition, a recipe that results in a polarity-inverted film stack is used. Fabricated FBARs are intended to operate in their second-order thickness-extensional mode ($n=2$) instead of their fundamental mode ($n=1$). In short, starting with silicon wafers, a bottom electrode is deposited and patterned, which is comprised of 50 nm AlN and 100 nm Mo. This is followed by deposition of an AlN film at 1 µm total thickness consisting of a 500 nm N-polar AlN layer followed by a 500 nm M-polar AlN layer, achieved by varying the $O_2$ percentage during deposition. Next, the top electrode of 100 nm Mo is deposited along with the 50 nm AlN passivation layer that makes the FBAR stack symmetric with the bottom electrode. A via is then made by etching through the AlN film stack using a dry etch to land selectively on the bottom Mo electrode. The stack symmetry is used to ensure that when operating in the second-order thickness-extensional mode, the acoustic wave stress concentrates in the polarity-inverted layers of the main AlN film. The full stack used contains AlN/Mo/PI-AlN/Mo/AlN, at 50/100/1000/100/50 nm, where the polarity-inverted (PI) AlN consists of two 500 nm films of opposing polarity. This is followed by the deposition and patterning of a thick, low-resistance Al routing layer and subsequent etching of release pits through the resonator stack to define the device boundary conditions. Finally, the devices are released via $XeF_2$.

### b. Lamb Wave Resonators

The simplified process flow can be found in Figure S8. Fabricated PI-LWRs are intended to operate in the S0 Lamb wave with the polarity template pitch determining the targeted frequency and mode number, which is based on the chosen wavelength. In short, starting with silicon wafers and using stepper lithography, a bottom electrode is deposited and patterned, which is comprised of 50 nm N-polar AlN and 100 nm Mo. The polarity template is then deposited with a recipe that results in M-polar AlN at 50 nm. The polarity template is then subsequently patterned to the desired lateral polarity regions. After a brief sputter etch, the PNL that serves to initiate self-propagating polarity at the M-polar polarity template is deposited. Then the main AlN film is deposited targeting 300 nm thickness using 100% $N_2$. Characterization of this film post AlN deposition is shown in Figure S9, verifying polarity-inversion. A via is made by etching through the AlN film stack using a dry etch to land selectively on the bottom Mo electrode. The top electrode of 10/100 nm Ti/Al is then deposited, followed by deposition and patterning of a thick, low-resistance Al routing metal. Next, the release pit etches the resonator stack to define the device boundary conditions. Lastly, $XeF_2$ is used to release the device. The mask layout contains both PI-LWR and unipolar FBARs. Measured linewidths for each polarity-inverted region are shown in Figure S10 for a reticle in the center of the 150 mm wafer and one on the very edge (Figure S9). Improvements in lithography can lead to higher $k_l^2$ in the resonators through more consistent linewidths.

### **c.** S-Parameter Measurements and Piezoelectric Coefficient Estimate

A Keysight VNA 5080b was used to measure S-parameters for both FBARs and LWRs. S-parameters were measured following short–open–load–through (SOLT) calibration. The thickness-extensional coupling coefficient $k_t^2$ and lateral coupling coefficient $k_l^2$ were extracted from the series ($f_s$) and parallel ($f_p$) resonant peaks. The $k_t^2$ equation in Eq. 1 is from the IEEE definition.[35] Meanwhile, the $k_l^2$ in Eq. 2 is from Ref. [36], which resembles the most consistent definition across LWR studies. The quality factor (Q) was extracted from the 3 dB resonance bandwidth. For piezoelectric coefficient estimation, thickness-mode coupling $k_t^2$ and frequency-extracted LWR coupling $k_l^2$ can be used in conjunction with the material’s elastic stiffness ($c_{ij}$) and compliance ($s_{ij}$).

$$k_t^2 = \frac{\pi}{2}\frac{f_s}{f_p} cot\left(\frac{\pi}{2}\frac{f_s}{f_p}\right) \qquad \text{Eq. 1}$$

$$k_l^2 = \frac{\pi^2}{8}\frac{f_p^2 - f_s^2}{f_s^2} \qquad \text{Eq. 2}$$

$$e_{33} = \sqrt{\frac{k_t^2}{1 - k_t^2} c_{33}\varepsilon_r\varepsilon_0} \qquad \text{Eq. 3}$$

$$d_{31} = -\sqrt{k_l^2 s_{11}^E \varepsilon_r \varepsilon_0} \qquad \text{Eq. 4}$$

$$e_{31} = \frac{d_{31} - s_{13}^E e_{33}}{s_{11}^E + s_{12}^E} \qquad \text{Eq. 5}$$

$$d_{33} = s_{33}^E e_{33} + 2 s_{13}^E e_{31} \qquad \text{Eq. 6}$$

# V. Acknowledgement

Sandia National Laboratories is a multi-mission laboratory managed and operated by National Technology & Engineering Solutions of Sandia, LLC (NTESS), a wholly owned subsidiary of Honeywell International Inc., for the U.S. Department of Energy’s National Nuclear Security Administration (DOE/NNSA) under contract DE-NA0003525. This written work is authored by an employee of NTESS. The employee, not NTESS, owns the right, title and interest in and to the written work and is responsible for its contents. Any subjective views or opinions that might be expressed in the written work do not necessarily represent the views of the U.S. Government. The publisher acknowledges that the U.S. Government retains a non-exclusive, paid-up, irrevocable, world-wide license to publish or reproduce the published form of this written work or allow others to do so, for U.S. Government purposes. The DOE will provide public access to results of federally sponsored research in accordance with the DOE Public Access Plan. Time-of-flight secondary ion mass spectrometry measurements were performed and provided by James Anthony (Tony) Ohlhausen using the Surface Analysis Laboratory at Sandia National Laboratories. This work was carried out in part at the Singh Center for Nanotechnology, which is supported by the NSF National Nanotechnology Coordinated Infrastructure Program under Grant NNCI-2025608. Additional support to the Nanoscale Characterization facility by the NSF through the University of Pennsylvania Materials Research Science and Engineering Center (MRSEC) (DMR-2309043) is acknowledged.

# Supplementary Information

## Deposition-Based Three-Dimensional Polarity Control of Sputtered Aluminum Nitride

Giovanni Esteves,[1,*] Travis R. Young,[1] Xiaolei Tong,[3] Paul G. Kotula,[2] Pedram Yousefian,[3] Zichen Tang,[3] Andrew I. Young,[1] Erica C. Feehery,[3] and Roy H. Olsson III[3]

1. Microsystems Engineering, Science and Applications (MESA) Complex, Sandia National Laboratories, Albuquerque, NM
2. Materials Characterization and Performance, Sandia National Laboratories, Albuquerque, NM
3. Department of Electrical and Systems Engineering, University of Pennsylvania, PA

* *Corresponding author: gesteve@sandia.gov*

# I. Supplementary Note | Lateral Polarity Control on Si

Lateral polarity control on Si, without using a metal, has implications for Si photonics, but polarity template conditions become stringent. The quality of polarity-inverted regions is influenced by modifications such as higher growth temperature, composition of the polarity template layer, and how the polarity nucleation layer (PNL) is formed. Depositions on Mo used a 1% $O_2$ polarity template of 50 nm at 350°C. Mimicking some of these conditions on Si led to the first demonstration resulting in mixed polarity on the patterned features that lacked a clear alternating phase piezoresponse force microscopy (PFM) response. To resolve this, samples were all deposited at 450°C, and the polarity template varied with different conditions of 0.66%, 1%, and 2% $O_2$ additions. Additionally, the PNL was deposited with 3% and 4% $O_2$ for its ~3 nm deposition, and for one wafer an optional 30 s $O_2$ exposure step was done before the PNL was deposited. The intent of the composition sweep is to explore lower $O_2$ growths with better crystallinity for the 50 nm template layer, and higher $O_2$ content depositions to force M-polar growth on Si, where achieving M-polar growth was more challenging than on Mo. Figure S3 shows a demonstration on a 200 mm diameter Si wafer using a 50 nm 0.66% $O_2$ polarity template and a ~3 nm PNL of 3% $O_2$ with an $O_2$ anneal of 30 s prior to PNL deposition. Theoretically, it should be possible to reduce the PNL layer to below 1 nm or to use an $O_2$ exposure step; however, the ability to achieve self-propagating polarity with those conditions is the real challenge in further scaling.

# II. Supplementary Figures

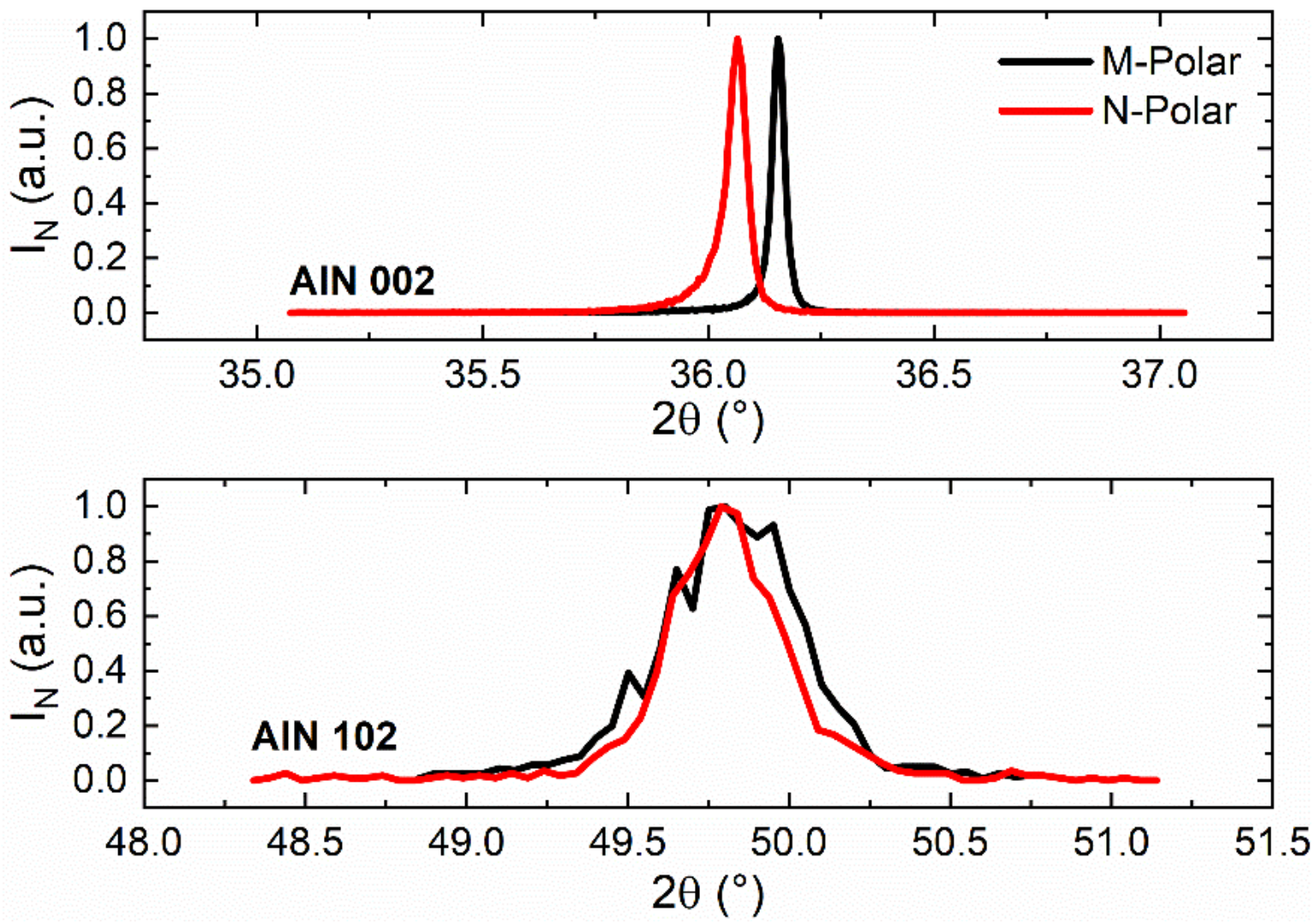

**Figure S1** Measured X-ray diffraction peaks of AlN 002 and AlN 102 of 500 nm metal-polar (M-polar) and nitrogen-polar (N-polar) AlN on sapphire. The M-polar AlN film was deposited with 1% $O_2$ that was continuously flowed throughout the entire deposition, which resulted in a tensile stress state on Si. The calculated *a* and *c* lattice parameters for the M-polar film are 3.1224 Å and 4.9648 Å, respectively. The N-polar film *a* and *c* lattice parameters are 3.1154 Å and 4.9772 Å, respectively. Comparing both, the M-polar film has an expanded *a*-axis and contracted *c*-axis parameter consistent with a tensile stress state relative to the N-polar film.

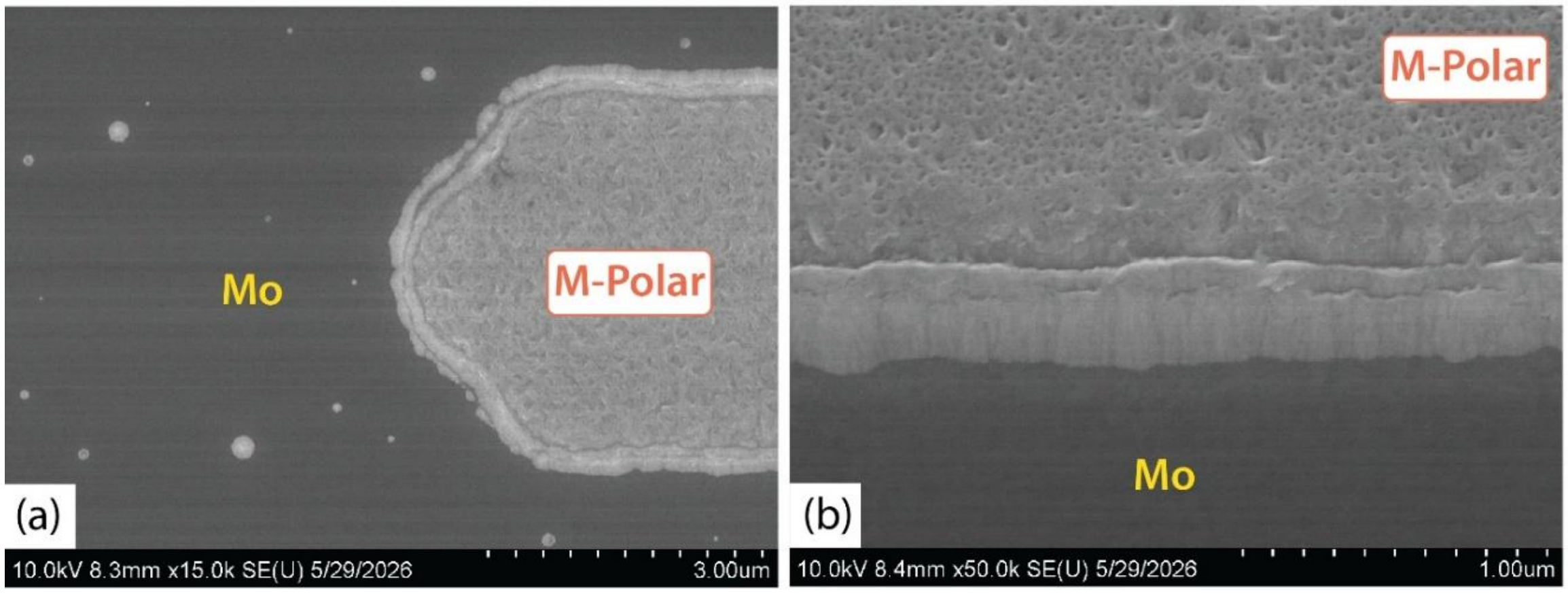

**Figure S2** Lateral polarity-inverted AlN features that were exposed to 6 M KOH until the N-polar region was fully etched, landing on Mo with plan view (a) and tilted view (b). The step height produced by the M-polar region results in ~350 nm, which is the 50 nm polarity template plus the 300 nm main AlN deposition that uses 100% $N_2$.

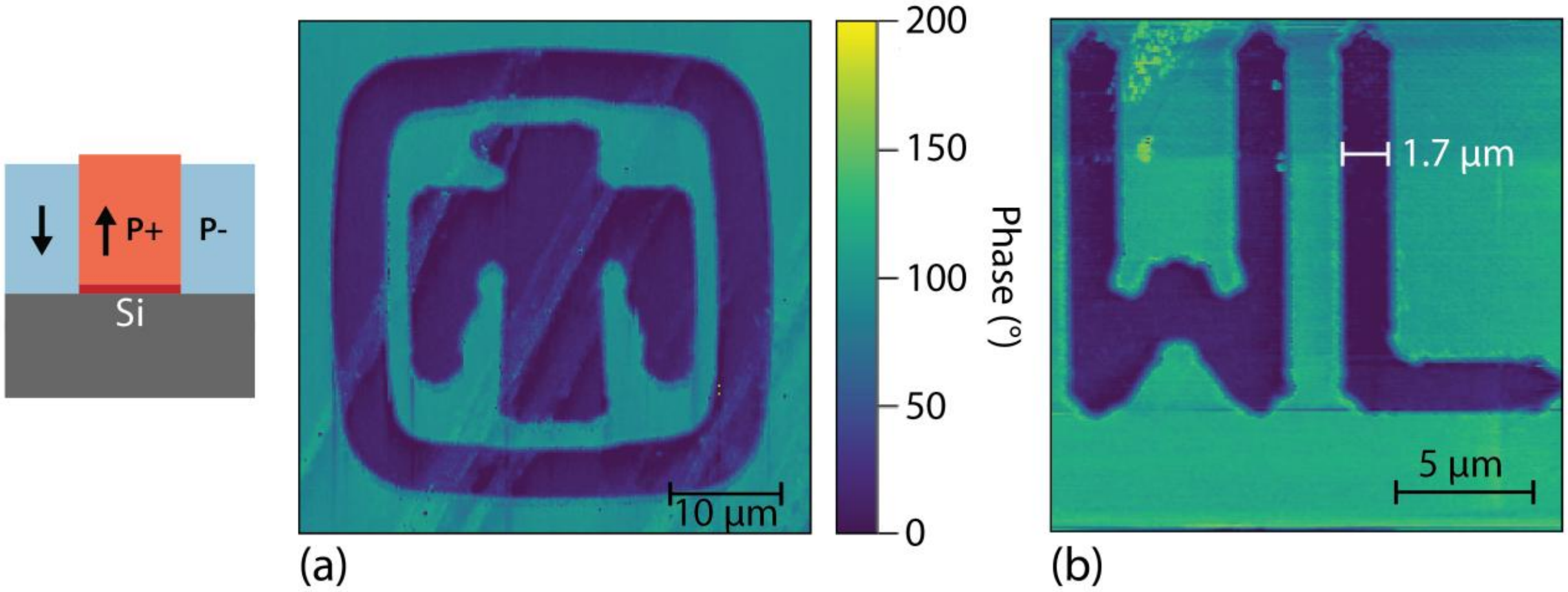

**Figure S3** Piezoresponse force microscopy (PFM) measurements of polarity-inverted AlN features on Si. The phase response shows M-polar as the dark region and N-polar as the green region.

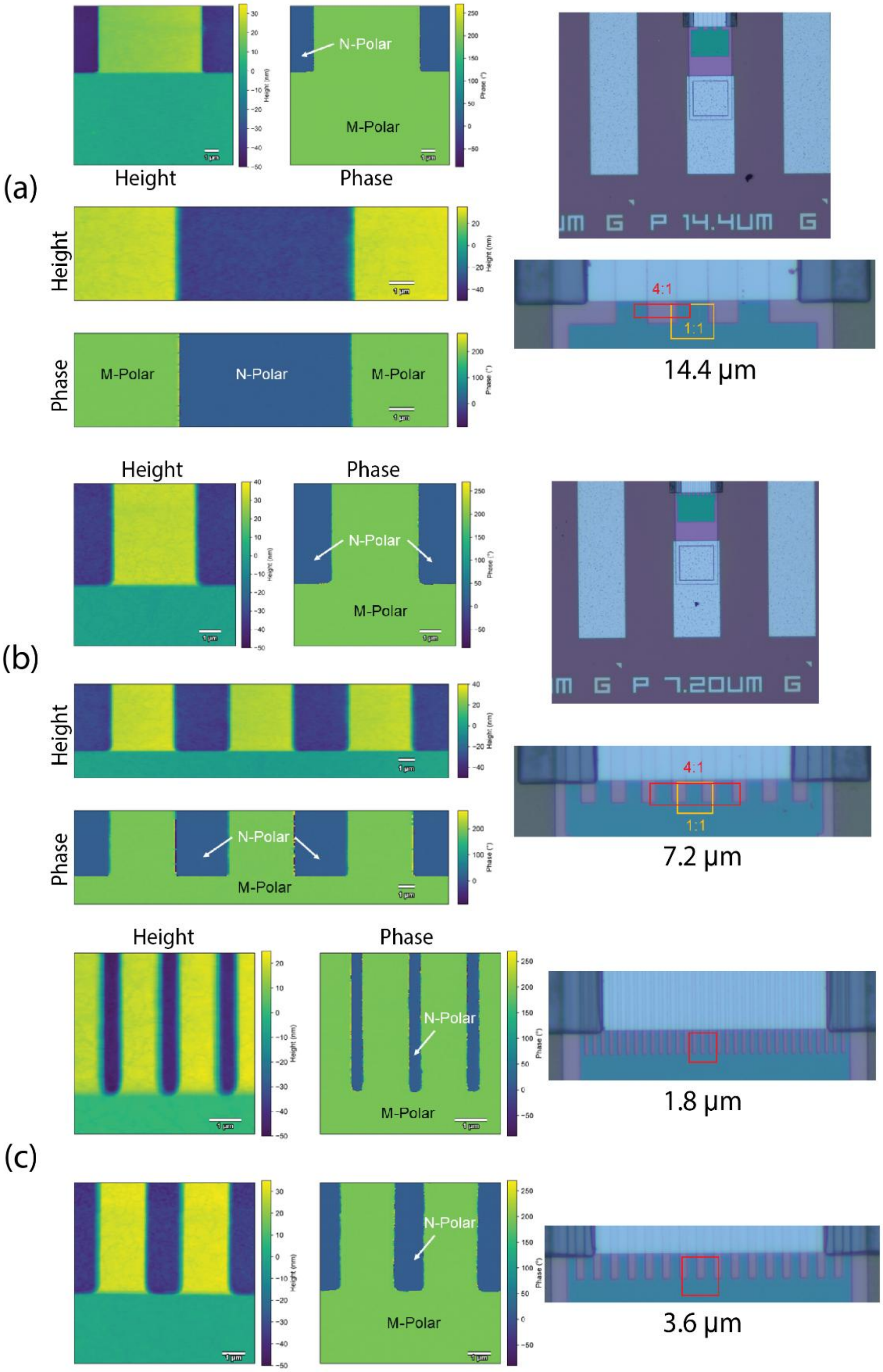

**Figure S4** PFM on PI-LWRs with varying polarity-inverted regions for the devices with pitch (a) 14.4 µm, (b) 7.2 µm, (c) 3.6 µm, and 1.8 µm. The polarity-inverted region width was targeted to follow the pitch divided by 2. This reticle is from the wafer center.

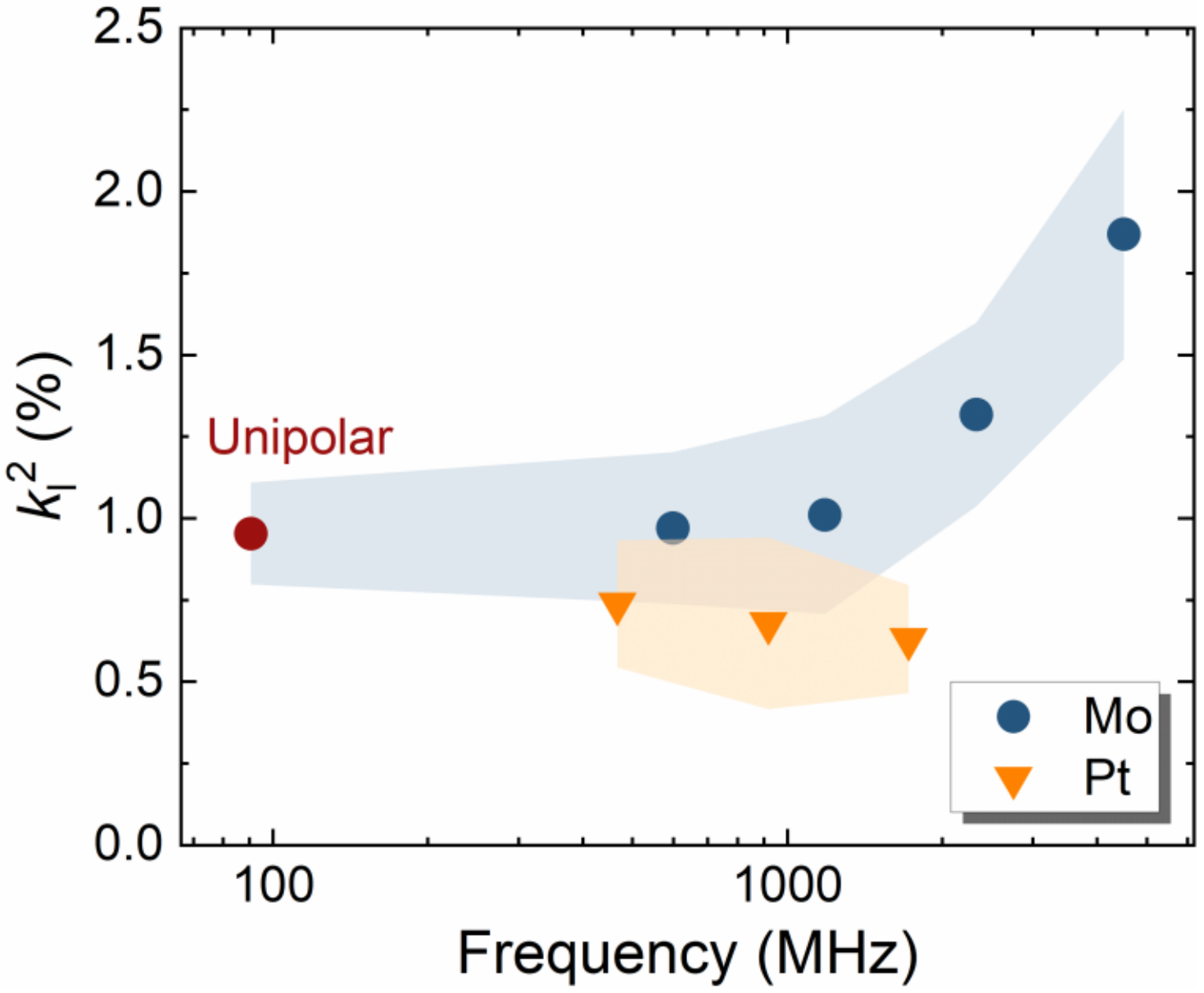

**Figure S5** Extracted $\boldsymbol{k_l^2}$, with shaded regions representing the standard deviation, for polarity-inverted Lamb wave resonators (PI-LWRs) made on Mo and Pt bottom electrodes. The devices on 150 nm Pt showed considerably lower $\boldsymbol{k_l^2}$ compared to those on Mo and had very weak unipolar LWR and FBAR responses that are not reported. The three points for Pt are for pitches of 14.4 μm, 7.2 μm, and 3.6 μm. The AlN film used for devices on Pt was 400 nm instead of 300 nm for the Mo bottom electrode. The use of Pt shifts the resonance frequency lower for each reported pitch.

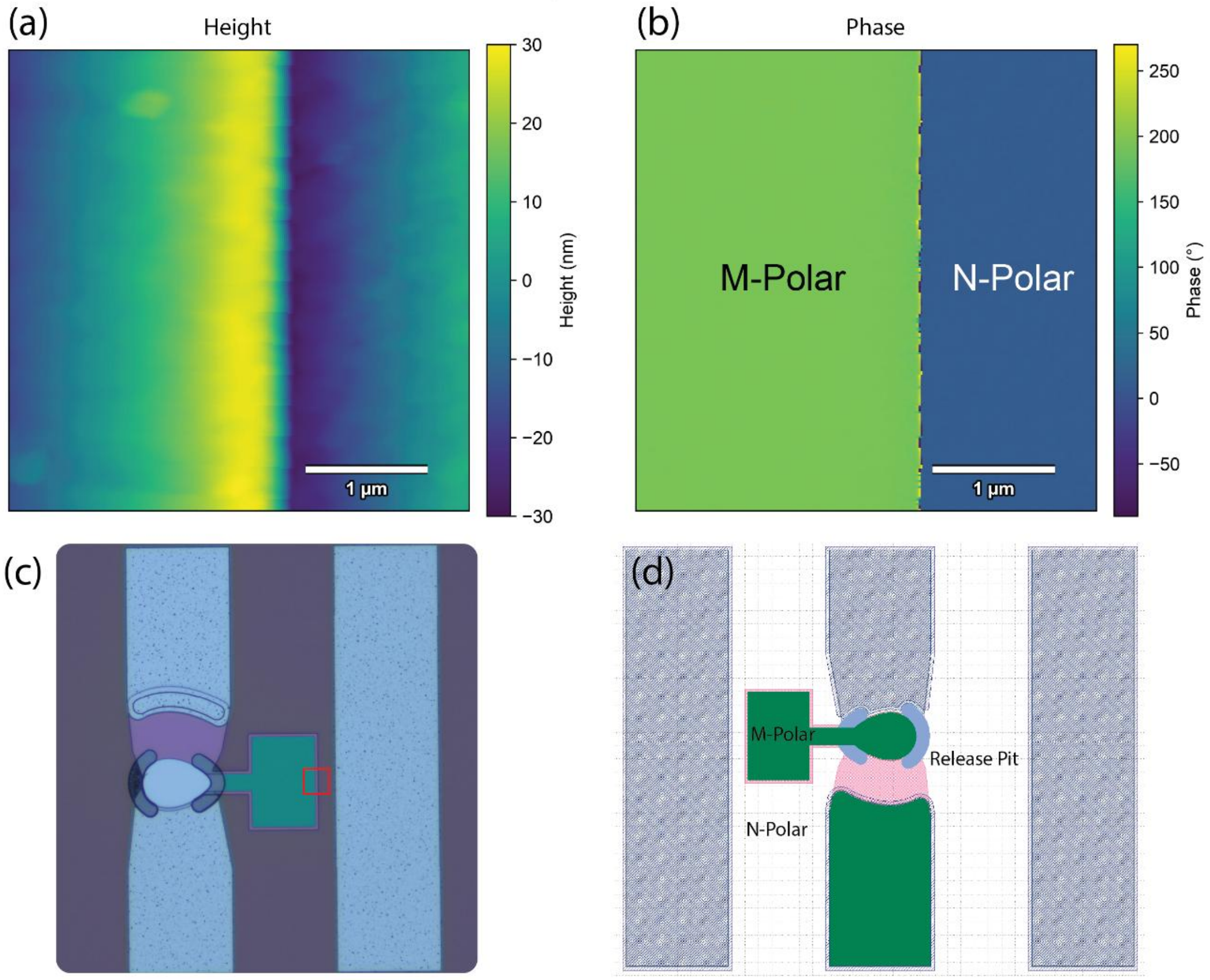

**Figure S6** (a, b) Piezoresponse force microscopy (PFM) of a unipolar M-polar FBAR with N-polar AlN grown in the field outside the FBAR active area, (c) optical image of FBAR and PFM area scan (red box), and (d) mask layout showing the polarity template layer (green) that enables M-polar AlN on the FBAR, which is later etched in processing.

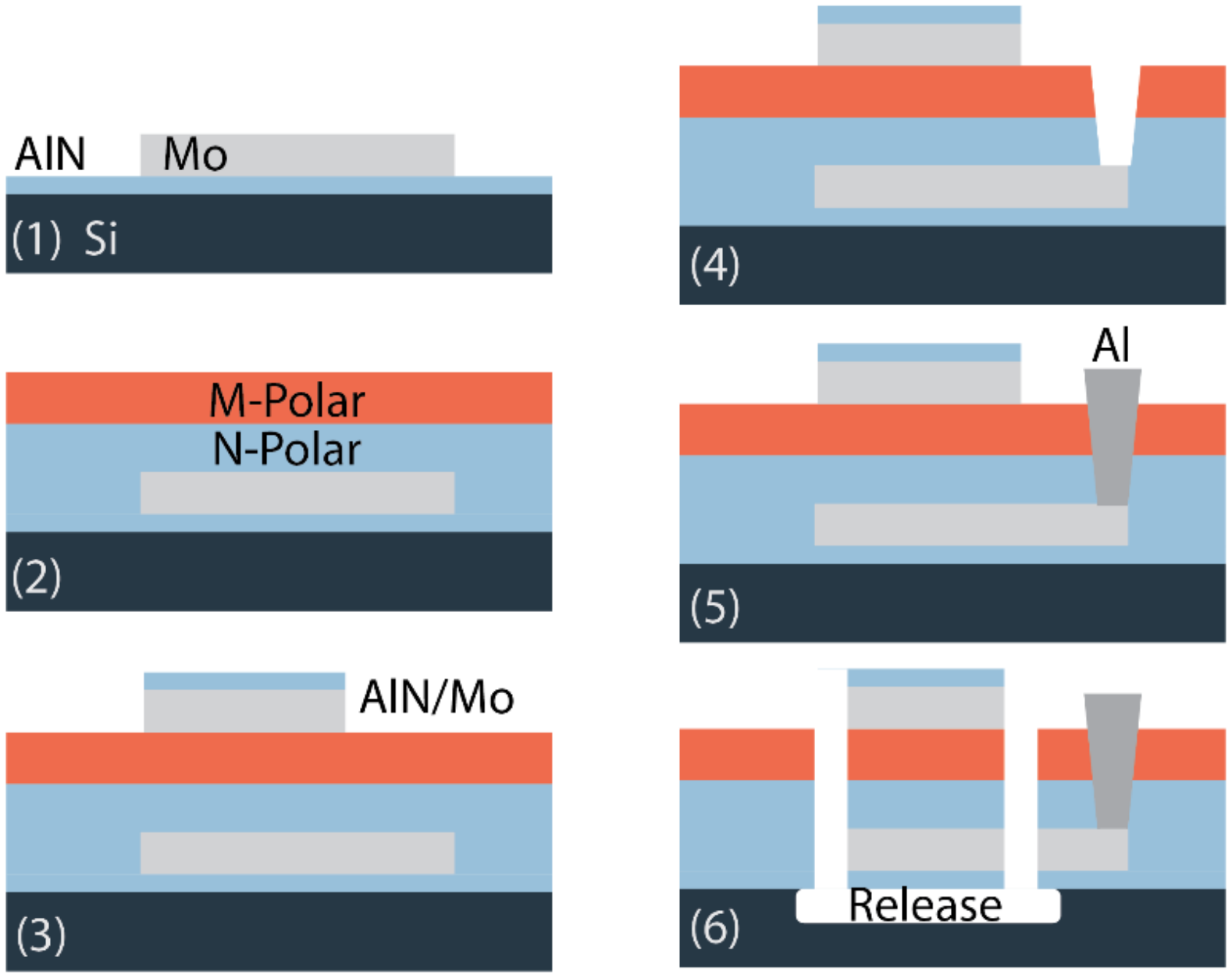

**Figure S7** Simplified process flow of polarity-inverted film bulk acoustic wave resonators (FBARs) with symmetric top and bottom electrodes. A polarity-inverted AlN film stack is used after patterning the bottom electrode and processing continues with top electrode deposition, via connection to access the bottom electrode, Al routing layer deposition, release pit to define resonator geometry, and device release in $XeF_2$.

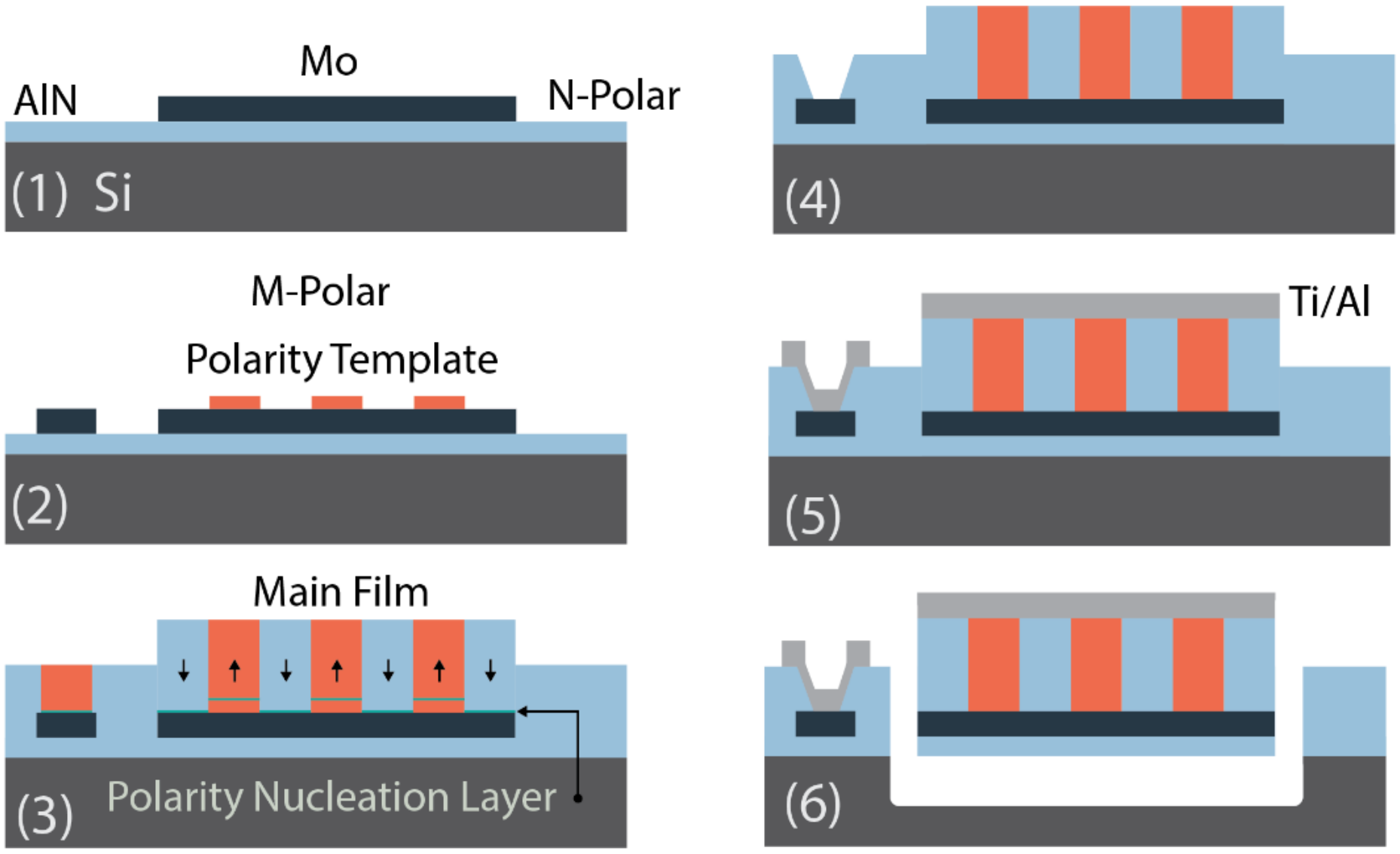

**Figure S8** Simplified process flow for fabricating PI-LWRs. The polarity template, polarity nucleation layer, and main film over the polarity template all result in M-polar AlN while adjacent regions remain N-polar.

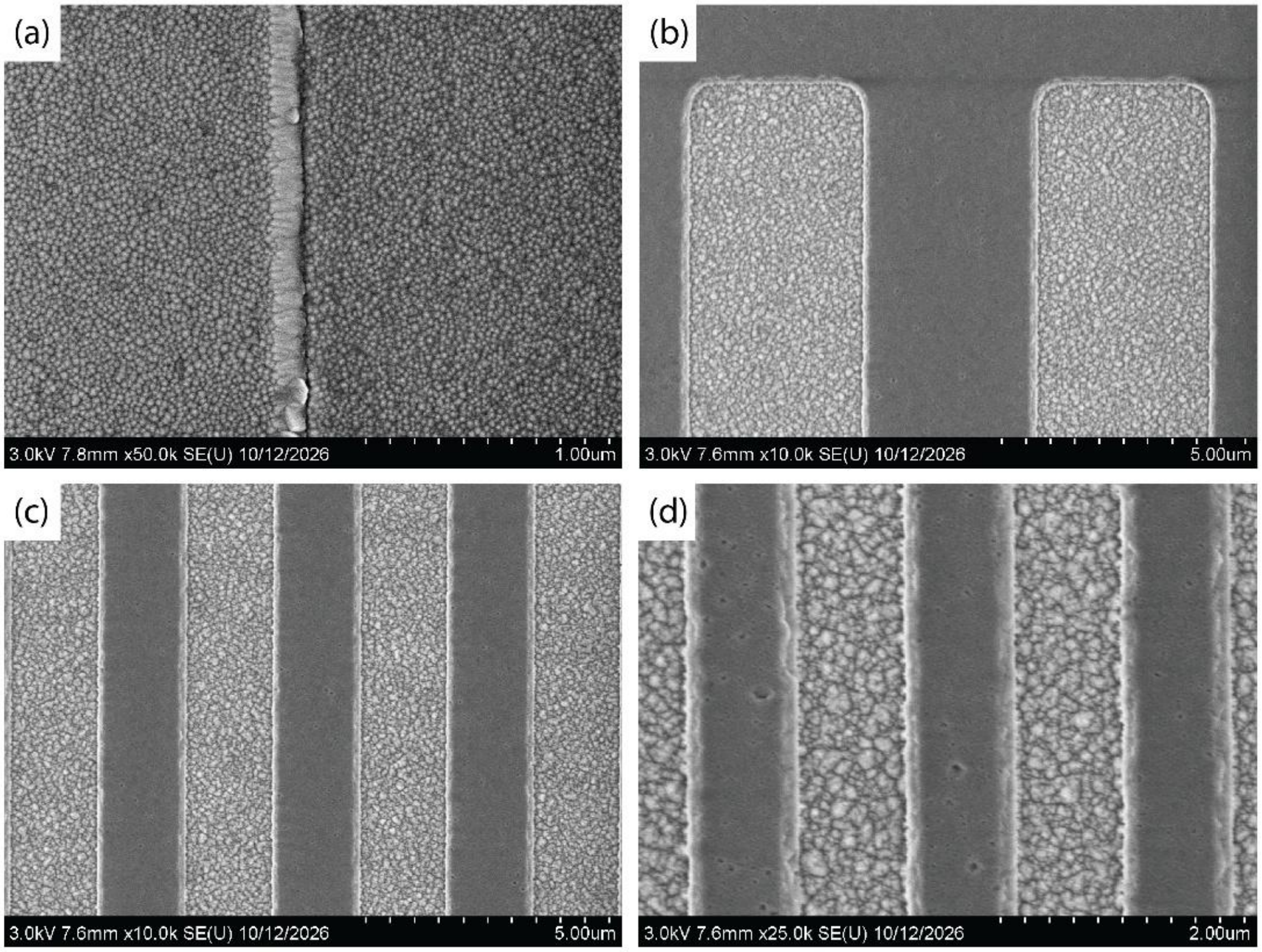

**Figure S9** Scanning electron microscopy (SEM) images of an AlN film, deposited with the PNL approach, post partial wet etching in developer for a reticle near the edge of the 150 mm wafer. These are from one reticle on the 150 mm Si wafer that contains the PI-LWR and unipolar LWR and FBAR. (a) As-deposited AlN film with M-polar on the left and N-polar on the right separated by the step height patterning of the polarity template, (b) 7.2 µm pitch, (c) 3.6 µm pitch and (d) 1.8 µm pitch, which is the smallest line width resolved at ~900 nm. The relative critical dimension (RCD) mismatch is calculated for each PI-LWR of 7.2 µm, 3.6 µm, and 1.8 µm pitches to be ~0%, 1.48%, and 4.82%. This is done with equation, $\boldsymbol{RCD = \frac{|W_1 - W_2|}{(W_1 + W_2)/2} * 100}$, where 0% would be matched linewidths and higher values represent asymmetry.

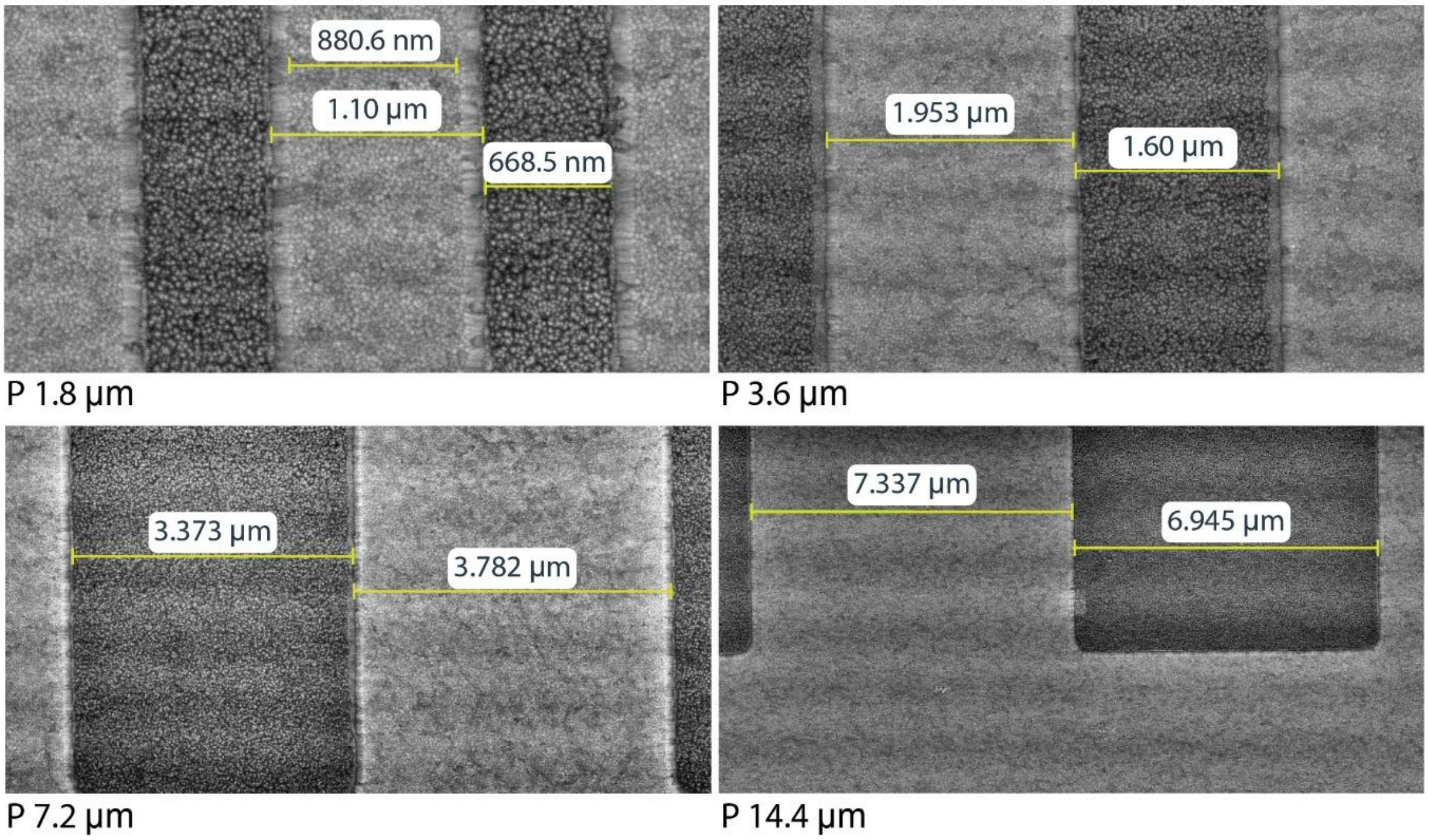

**Figure S10** SEM images of AlN films on regions from **Figure S4**, which correspond to the center of the 150 mm wafer. Images are post-fabrication of PI-LWR and before $XeF_2$ release. As the pitch gets smaller, the loss of 50% duty cycle is exacerbated. The relative critical dimension (RCD) mismatch is calculated for each PI-LWR from largest to smallest pitch to be 5.49%, 11.4%, 19.9%, and 27.4%. This is done with equation, $\boldsymbol{RCD = \frac{|W_1 - W_2|}{(W_1 + W_2)/2} * 100}$, where 0% would be matched linewidths and higher values represent asymmetry. A lower overall RCD is seen in **Figure S9** for reticles that approach the edge of the wafer.